\documentclass[twocolumn]{aastex701}

\usepackage{xcolor}
\newcommand{\todo}[1]{\textcolor{red}{[#1]}}
\newcommand{\msun}{M_\odot}
\newcommand{\Ha}{\ensuremath{\mathrm{H}\alpha}}
\newcommand{\Hb}{\ensuremath{\mathrm{H}\beta}}
\newcommand{\Hg}{\ensuremath{\mathrm{H}\gamma}}
\newcommand{\oiii}{\mbox{[\ion{O}{3}]}}
\newcommand{\oii}{\mbox{[\ion{O}{2}]}}
\newcommand{\nii}{\mbox{[\ion{N}{2}]}}
\newcommand{\sii}{\mbox{[\ion{S}{2}]}}
\newcommand{\oi}{\mbox{[\ion{O}{1}]}}
\newcommand{\nev}{\mbox{[\ion{Ne}{5}]}}
\newcommand{\neiii}{\mbox{[\ion{Ne}{3}]}}
\newcommand{\src}{C25-241284}
\newcommand{\zspec}{5.919}

\shorttitle{An X-ray-selected reddened broad-line AGN at $z=5.92$}
\shortauthors{Cappelluti et al.}

\begin{document}

\title{A Chandra-selected, dust-reddened broad-line AGN at $z=5.919$ in COSMOS-Web}

\author[gname=Nico,sname=Cappelluti]{Nico Cappelluti}
\affiliation{Department of Physics, University of Miami, Coral Gables, FL 33124, USA}
\email[show]{ncappelluti@miami.edu}

\author[orcid=0000-0003-3596-8794]{Hollis B. Akins}
\affiliation{Department of Astrophysical Sciences, Princeton University, 4 Ivy Lane, Princeton, NJ 08544, USA}
\email{\todo{email}}

\author[orcid=0009-0008-1481-0238]{Naomi F. Carl}
\affiliation{Department of Physics, University of California, Santa Barbara, Santa Barbara, CA 93106, USA}
\email{nfcarl@ucsb.edu}

\author[orcid=0000-0002-0930-6466]{Caitlin M. Casey}
\affiliation{Department of Physics, University of California, Santa Barbara, Santa Barbara, CA 93106, USA}
\affiliation{Cosmic Dawn Center (DAWN), Denmark}
\email{\todo{email}}

\author[orcid=0000-0002-2115-1137]{Francesca Civano}
\affiliation{NASA Goddard Space Flight Center, Greenbelt, MD 20771, USA}
\email{francesca.m.civano@nasa.gov}

\author[0000-0002-9382-9832]{Andreas L. Faisst}
\email{afaisst@caltech.edu}
\affiliation{IPAC, California Institute of Technology, 1200 E. California Blvd. Pasadena, CA 91125, USA}

\author[0000-0001-7201-5066]{Seiji Fujimoto}
\affiliation{David A. Dunlap Department of Astronomy and Astrophysics, University of Toronto, 50 St. George Street, Toronto, Ontario, M5S 3H4, Canada}
\affiliation{Dunlap Institute for Astronomy and Astrophysics, 50 St. George Street, Toronto, Ontario, M5S 3H4, Canada}
\email{seiji.fujimoto@utoronto.ca}

\author[orcid=0000-0001-9840-4959,gname=Kohei,sname=Inayoshi]{Kohei Inayoshi}
\affiliation{Kavli Institute for Astronomy and Astrophysics, Peking University, Beijing 100871, China}
\email{inayoshi@pku.edu.cn}

\author[0009-0000-3672-0198,gname=Aidan,sname=Kaminsky]{Aidan J. Kaminsky}
\affiliation{Department of Physics, University of Miami, Coral Gables, FL 33124, USA}
\email{\todo{email}}

\author[orcid=0000-0001-9187-3605]{Jeyhan S. Kartaltepe}
\affiliation{Laboratory for Multiwavelength Astrophysics, School of Physics and Astronomy, Rochester Institute of Technology, 84 Lomb Memorial
Drive, Rochester, NY 14623, USA}
\email{jeyhan@astro.rit.edu}

\author[orcid=0000-0003-3216-7190]{Erini Lambrides}
\affiliation{Astrophysics Science Division, NASA Goddard Space Flight Center, 8800 Greenbelt Rd, Greenbelt, MD 20771, USA}
\affiliation{Department of Astronomy, University of Maryland, College Park, MD 20742, USA}
\affiliation{Center for Research and Exploration in Space Science and Technology, NASA/GSFC, Greenbelt, MD 20771 USA}
\email{erini.lambrides@nasa.gov}

\author[0000-0003-0427-8387]{R. Michael Rich}
\affiliation{Department of Physics and Astronomy, University of California, Los Angeles, Los Angeles, CA 90095-1547, USA}
\email{\todo{email}}

\author{J.~Sterling}
\affiliation{Department of Physics, University of Miami, Coral Gables, FL 33124, USA}
\email{\todo{email}}

\author[0009-0003-4742-7060]{Takumi S. Tanaka}
\affiliation{Kavli Institute for the Physics and Mathematics of the Universe (WPI), The University of Tokyo Institutes for Advanced Study, The University of Tokyo, Kashiwa, Chiba 277-8583, Japan}
\affiliation{Department of Astronomy, Graduate School of Science, The University of Tokyo, 7-3-1 Hongo, Bunkyo-ku, Tokyo 113-0033, Japan}
\affiliation{Center for Data-Driven Discovery, Kavli IPMU (WPI), UTIAS, The University of Tokyo, Kashiwa, Chiba 277-8583, Japan}
\email{takumi.tanaka@ipmu.jp}

\begin{abstract}
X-ray selection finds accreting black holes regardless of obscuration, yet few X-ray-selected AGN have been spectroscopically confirmed at $z\gtrsim6$. Among the Chandra sources in COSMOS-Web with high-redshift COSMOS2025 counterparts, only \src\ (ADRIANO) has a secure association and a spectroscopic redshift. NIRSpec PRISM places it at $z=\zspec$ and reveals broad \Ha\ (FWHM $=5670\pm260$\,km\,s$^{-1}$), weak broad \Hb\ and no detected broad \ion{Mg}{2}: a type 1.8--1.9 AGN whose broad-line region is reddened by $A_V\approx2.8$. Chandra detects $\approx13$ net counts ($L_{2-10}\approx1.6\times10^{44}$\,erg\,s$^{-1}$); unlike many JWST-selected broad-line AGN, ADRIANO has the X-ray-to-bolometric luminosity ratio of lower-redshift AGN. The single-epoch black-hole mass is $\log(M_{\rm BH}/\msun)=8.8\pm0.2$ and the Eddington ratio $\lambda_{\rm Edd}=0.07\pm0.05$. Unlike the little red dots, it has a resolved host ($r_e\approx1$\,kpc); joint spectral and photometric fits including the reddened AGN continuum give $M_*\approx10^{10.3-10.4}\,\msun$, half of it assembled within the last $\sim100$\,Myr, so the black hole is $\approx3\%$ of the stellar mass. As the only such source in the $\approx0.5$\,deg$^2$ field, it implies a space density $\gtrsim2\times10^{-7}$\,Mpc$^{-3}$ for $L_{2-10}\gtrsim10^{44}$\,erg\,s$^{-1}$ at $5.5<z<6.5$, consistent with the X-ray luminosity function and $\sim50$ times below that of fainter JWST broad-line AGN. Growth from a $10^5$--$10^6\,\msun$ seed requires a time-averaged Eddington ratio of 0.5--0.7 for a radiative efficiency of 0.1, and a stellar-mass seed nearly continuous Eddington-limited growth. Had the current Eddington ratio held over the past 200\,Myr, most of the black-hole mass would predate the host's recent assembly, consistent with a heavy seed, although the seed mass is not uniquely constrained.
\end{abstract}


\section{Introduction} \label{sec:intro}

How the first supermassive black holes grew is one of the central questions of high-redshift astrophysics. Quasars with $M_{\rm BH}\sim10^{9}\,\msun$ are in place less than a billion years after the Big Bang \citep[for a review see][]{Fan2023}, which requires either seeds much heavier than stellar remnants or sustained near- or super-Eddington accretion from light seeds \citep{Volonteri2010,Inayoshi2020}. Luminous quasars, however, are the tip of the distribution; the bulk of black-hole growth at these epochs happens in lower-luminosity and frequently obscured systems \citep{Hickox2018}.

X-ray selection provides a complementary way to find such systems, including those obscured at optical wavelengths. Hard X-rays penetrate large columns of gas and dust, are produced in the immediate vicinity of the black hole, and above $L_{\rm X}\sim10^{42}$\,erg\,s$^{-1}$ are rarely contaminated by star formation \citep{Brandt2015}. At $z\gtrsim5$ the observed soft band samples rest-frame energies above $\sim3$\,keV, allowing many obscured AGN to remain detectable. Deep Chandra surveys have therefore been the reference for the census of accreting black holes out to $z\sim5$ \citep{Vito2018}. In COSMOS, the C-COSMOS and COSMOS-Legacy surveys \citep{Elvis2009,Civano2016} identified 174 X-ray AGN at $z>3$, but only nine at $z>5$, and the highest spectroscopic redshift was $z=5.3$ \citep{Capak2011,Marchesi2016a,Marchesi2016b}.

Above $z\approx6$, the current X-ray-detected population consists of a small and varied set of objects, ranging from luminous quasars to extreme galaxies. Wide-area surveys have serendipitously detected optically known quasars at $z=6.2$--6.6 \citep{Medvedev2020,BarlowHall2022,Wolf2023}, and targeted observations have characterized the X-ray properties of luminous $z>6$ quasars \citep{Vito2019}. At the other extreme, two $z\approx10$ galaxies behind the lensing cluster Abell~2744, UHZ1 and GHZ9, are associated with $\approx4\sigma$ Chandra sources \citep{Bogdan2024,Goulding2023,Kovacs2024,Napolitano2024}; their faintness, the intracluster emission and, for GHZ9, a positional offset make them difficult to interpret \citep[see e.g.][]{2026ApJ..1010..164Z}, but they have been used to argue for heavy black-hole seeds \citep{2024ApJ...960L...1N}.

Targeted X-ray spectroscopy has also revealed unusual coronal properties in luminous quasars at these epochs. The HYPERION (HYPerluminous quasars at the Epoch of ReionizatION) program uses a 2.4\,Ms XMM-Newton survey to study quasars whose black holes required particularly rapid early growth. From the first-year spectra of ten sources, \citet{Zappacosta2023} measured a mean photon index $\Gamma\approx2.4\pm0.1$, steeper than in lower-redshift quasars of comparable luminosity or accretion rate. An unusually low high-energy cutoff offers an alternative description, pointing to different coronal conditions. An expanded sample of 28 luminous quasars at $z\simeq5.85$--7.56 confirms that steep continua are widespread, without a statistically significant correlation between coronal spectral parameters and black-hole growth indicators \citep{Tortosa2026Hyperion}. These results motivate extending X-ray studies to less luminous AGN to test whether the coronal properties of luminous quasars also characterize the broader population of accreting black holes at these epochs.

Meanwhile, JWST has uncovered a large population of faint broad-line AGN at $z=4$--11 through rest-frame optical spectroscopy \citep{Kocevski2023,Harikane2023,Maiolino2024,Matthee2024,Greene2024,Kocevski2024}, including compact, red sources \citep[``little red dots'';][]{Matthee2024,Akins2024}. Their black holes appear over-massive with respect to their hosts \citep{Pacucci2023}, although selection effects play a role \citep{Li2025}. Strikingly, these AGN are almost all undetected in X-rays, individually and in stacks \citep{Yue2024,Ananna2024,Maiolino2025,Sacchi2025}, and the stacked signal of the narrow-line population points to Compton-thick obscuration \citep{Comastri2025}. Only a handful of little red dots, at $z\approx3$--4.7, have individual X-ray detections, with moderate columns, $N_{\rm H}\sim10^{22.4}$--$10^{23.3}$\,cm$^{-2}$ \citep{Kocevski2024,Hviding2026}. Whether the X-ray weakness of the population is intrinsic, as inferred for some red quasars at $z\approx2$--3 \citep{Ma2024}, or due to absorption is debated \citep{Maiolino2025,Lambrides2026,Sacchi2025}, and an X-ray-selected AGN at the same epoch, characterized with the same JWST data, provides a direct reference point.

Here we present the first such object in COSMOS. Our search of the Chandra catalogs in the COSMOS-Web area identified one secure counterpart with a JWST-based photometric redshift above six and an available spectrum: \src\ (ADRIANO: AGN, Dust-Reddened, Identified Again by NIRSpec Observations). The spectrum confirms a reddened broad-line AGN at $z=\zspec$, close to its photometric redshift of $z_{\rm phot}=6.03$. Section~\ref{sec:select} describes the selection and identification, Section~\ref{sec:obs} the Chandra and JWST observations, Section~\ref{sec:spec} the NIRSpec spectrum, Section~\ref{sec:xspec} the X-ray spectrum, Section~\ref{sec:host} the host galaxy, Section~\ref{sec:bh} the black hole, and Section~\ref{sec:disc} the implications for black-hole growth and seeding. We use $H_0=70$\,km\,s$^{-1}$\,Mpc$^{-1}$, $\Omega_m=0.3$, $\Omega_\Lambda=0.7$; at $z=\zspec$ the Universe is 933\,Myr old and $1''$ corresponds to 5.75\,kpc. Magnitudes are AB.

\section{Selection and identification} \label{sec:select}

\begin{figure*}[t!]
\plotone{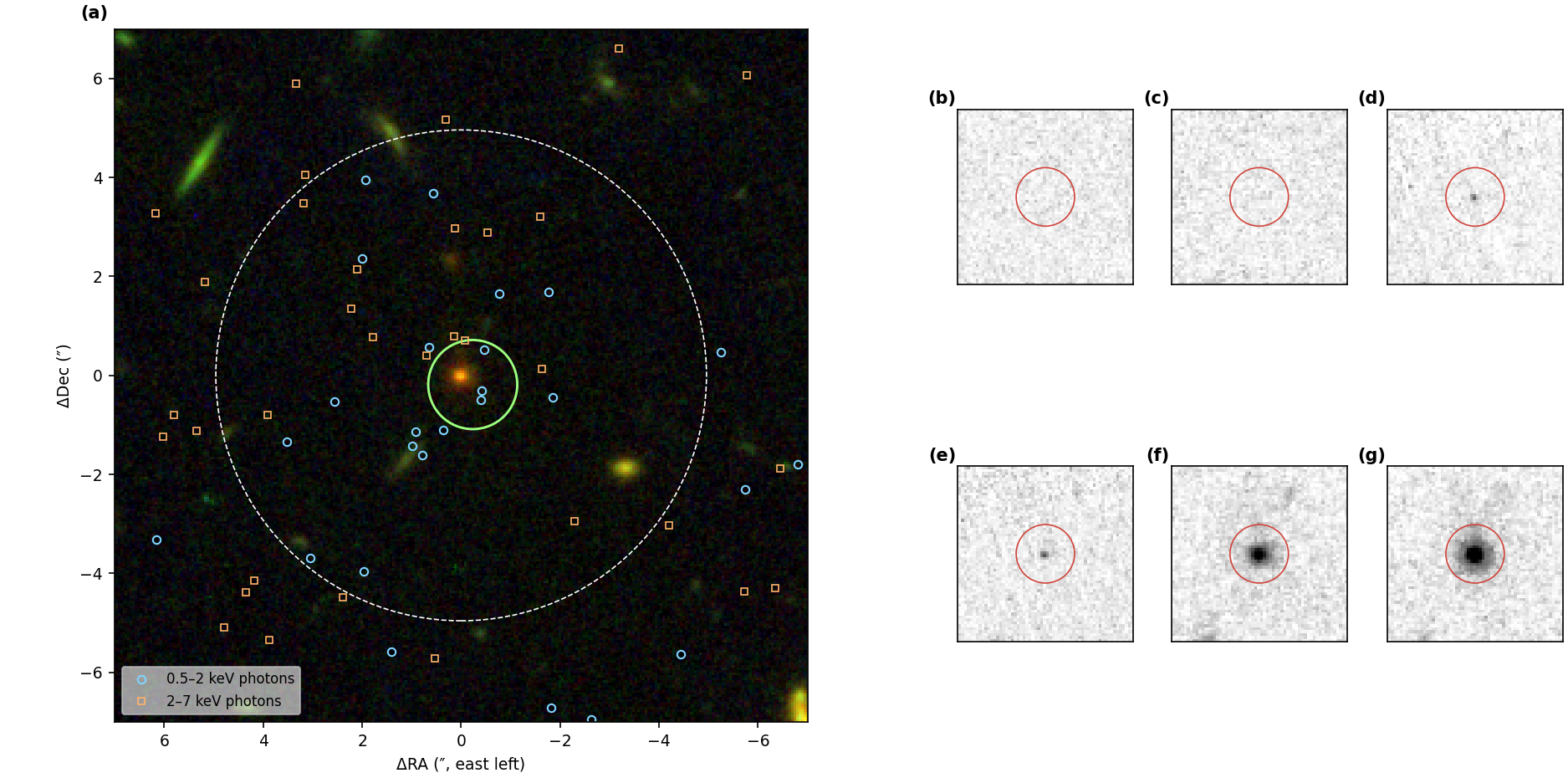}
\caption{ADRIANO in X-rays and with JWST. (a) COSMOS-Web NIRCam color image (blue F115W, green F277W, red F444W; $14''\times14''$) with every Chandra photon within $7''$: 0.5--2\,keV (blue circles) and 2--7\,keV (orange squares). The dashed circle is the exposure-weighted 90\% encircled-energy radius ($5.0''$) and the green circle the C-COSMOS position of cid\_3440 with its $0.9''$ uncertainty. (b)--(g) $3''\times3''$ stamps in HST/ACS F606W and F814W from COSMOS \citep{Koekemoer2007} and CANDELS \citep{Grogin2011,Koekemoer2011} and NIRCam F115W, F150W, F277W and F444W from COSMOS-Web \citep{Casey2023} (asinh stretch); the red circle has a radius of $0.5''$.\label{fig:images}}
\end{figure*}

We matched the X-ray sources of the C-COSMOS and COSMOS-Legacy catalogs \citep{Elvis2009,Civano2016} in the area covered by COSMOS-Web \citep{Casey2023} to the COSMOS2025 catalog \citep{Shuntov2025}, whose photometric redshifts include the NIRCam bands. In the 0.5--2\,keV band the C-COSMOS catalog reaches $1.9\times10^{-16}$\,erg\,s$^{-1}$\,cm$^{-2}$ in its deepest regions \citep{Elvis2009}, and COSMOS-Legacy $2.2\times10^{-16}$\,erg\,s$^{-1}$\,cm$^{-2}$, with 20\% (50\%) completeness at $3.9\,(4.9)\times10^{-16}$\,erg\,s$^{-1}$\,cm$^{-2}$ \citep{Civano2016}; the depth at the position of ADRIANO is given in Section~\ref{sec:chandra}. Ten X-ray sources have a counterpart with $z_{\rm phot}>6$ within $2''$, or within the X-ray positional error where that is larger, but in most of them the high-redshift galaxy is not the X-ray source. In eight cases it lies 1.4--2.0$''$ from the X-ray position, which coincides instead with a brighter galaxy at $z\approx1.8$--3.1 \citep{Marchesi2016a}. In a ninth, the counterpart is an F150W dropout with a bimodal redshift distribution ($z\approx12$ or $\approx3.9$) in a group of galaxies at $z\approx3.5$--3.9, and is most likely a dusty AGN at the lower redshift. ADRIANO is the only one with both a sub-arcsecond match ($0.30''$, within the $0.9''$ positional error) and a well-constrained photometric redshift ($z=6.03$, 68\% range 5.95--6.06), and it is the only NIRCam source within the X-ray error circle (Figure~\ref{fig:images}).

We then looked for spectra of all ten counterparts in the COSMOS spectroscopic compilation \citep{Khostovan2025}, the DAWN JWST Archive (DJA v4.6) and the JWST archive. Only ADRIANO has a spectrum of the candidate counterpart itself, obtained in a NIRSpec multi-object field of GO~7417 (Section~\ref{sec:nirspec}). In four of the eight offset cases the brighter galaxy at the X-ray position has been observed, at $z=1.8$--3.9, consistent with it being the true counterpart.

The X-ray source associated with ADRIANO is cid\_3440 \citep{Civano2012,Civano2016}. Before JWST it had already been matched to the same object (ID 840065 in the catalog of \citealt{Ilbert2009}), with a photometric redshift of 3.05 \citep{Marchesi2016a}; we explain the difference from the JWST-based value in Section~\ref{sec:photz}.

\section{Observations} \label{sec:obs}

\subsection{Chandra} \label{sec:chandra}
The position of ADRIANO (09:59:33.469, +01:57:57.89; J2000) was observed in four 2006--2007 C-COSMOS ACIS-I pointings \citep{Elvis2009} and twelve ACIS-I observations taken in 2026 by the COSMOS-WebX program (PI E.~Lambrides; ObsIDs 30069--32413; public data); no COSMOS-Legacy pointing covers it. The source lies 4.2--7.0$'$ from the aim points, and the total exposure at its position, corrected for vignetting with the exposure maps, is 340\,ks (173\,ks in 2007 and 166\,ks in 2026). We used the cleaned level-2 event files, processed with CIAO 4.18.0 \citep{Fruscione2006} and CALDB 4.12.4, and extracted counts in a circle enclosing 90\% of the point-spread function at each pointing's off-axis angle (radius 3.5--6.6$''$, exposure-weighted mean $5.0''$). The background was measured in an annulus between 3 and 6 times that radius, with circles around other cataloged X-ray sources removed and the lost area accounted for.

The 0.5--2\,keV band contains 18 counts against $4.6$ expected from the background (Table~\ref{tab:xray}); the probability of at least 18 counts from the background alone is $1.7\times10^{-6}$. For a false-detection probability of $2\times10^{-5}$ in this aperture, the 2007 data reach a 0.5--2\,keV flux of $3.6\times10^{-16}$\,erg\,s$^{-1}$\,cm$^{-2}$ at this position ($\Gamma=1.9$) and all the data $3.3\times10^{-16}$\,erg\,s$^{-1}$\,cm$^{-2}$, so ADRIANO, with $3.5\times10^{-16}$\,erg\,s$^{-1}$\,cm$^{-2}$ (Section~\ref{sec:xspec}), lies at the local detection limit. The source is detected in both epochs. At its position the 0.5--2\,keV effective area per unit exposure in 2026 is about a quarter of that in 2007, because of the contamination of the ACIS filters and the different off-axis angles, so a constant flux predicts 10.6 and 2.6 net counts in the two epochs, against 9.9 and 3.5 observed; the counts are consistent with a constant flux (likelihood-ratio probability 0.6), and there is no evidence of variability. The source is not detected in the 2--7\,keV band, where the $3\sigma$ upper limit is 14 net counts (Table~\ref{tab:xray}).

\begin{deluxetable}{lccccc}
\tablecaption{Chandra photometry of ADRIANO\label{tab:xray}}
\tablehead{\colhead{Epoch} & \colhead{Band} & \colhead{$t_{\rm exp}$} & \colhead{$S$} & \colhead{$B$} & \colhead{Net}\\
\colhead{} & \colhead{(keV)} & \colhead{(ks)} & \colhead{} & \colhead{} & \colhead{}}
\startdata
2007 & 0.5--2 & 173 & 13 & 3.1 & $9.9^{+4.7}_{-3.6}$ \\
2007 & 2--7   & 173 & 6  & 8.6 & $<9.0$ \\
2026 & 0.5--2 & 166 & 5  & 1.5 & $3.5^{+3.4}_{-2.2}$ \\
2026 & 2--7   & 166 & 7  & 4.9 & $<14.3$ \\
All  & 0.5--2 & 340 & 18 & 4.6 & $13.4^{+5.3}_{-4.2}$ \\
All  & 2--7   & 340 & 13 & 13.6 & $<14.3$ \\
\enddata
\tablecomments{$S$: counts in the aperture; $B$: expected background counts. Errors on the net counts are the $1\sigma$ Poisson confidence limits on $S$ \citep{Gehrels1986}; upper limits are $3\sigma$, computed as the upper limit on $S$ minus $B$.}
\end{deluxetable}

\subsection{NIRCam imaging and multiwavelength photometry} \label{sec:nircam}
COSMOS-Web \citep{Casey2023} imaged ADRIANO in F115W, F150W, F277W and F444W \citep{Rieke2023}; the source is bright in the long-wavelength bands (F444W $=23.46$) and faint in the short-wavelength ones (F150W $=25.98$). We used the DJA mosaics \citep{Valentino2023} at $0.05''$ per pixel for the morphological analysis, and the COSMOS2025 model-fitting photometry in 35 bands from the ground-based $u$ band to IRAC \citep{Shuntov2025} to model the spectral energy distribution (SED), with EAZY templates \citep{Brammer2008} for the photometric redshift (Section~\ref{sec:photz}) and Bagpipes stellar-population models with a reddened AGN component \citep{Carnall2018} for the host (Section~\ref{sec:pipes}). The source is not covered by MIRI imaging and is not detected at longer wavelengths: forced photometry at its position in the Spitzer/MIPS 24\,$\mu$m \citep{Sanders2007}, Herschel/PACS \citep{Lutz2011} and SPIRE \citep{Oliver2012} maps gives $3\sigma$ limits of 0.06\,mJy at 24\,$\mu$m, 5.5 and 12\,mJy at 100 and 160\,$\mu$m and 18--21\,mJy at 250--500\,$\mu$m (including confusion), and the SCUBA-2 850\,$\mu$m catalog of \citet{Simpson2019} has no source within $30''$. We compare these limits with the models of Section~\ref{sec:pipes}. The source is also undetected in the VLA-COSMOS 3\,GHz survey \citep{Smolcic2017}, which implies $L_{1.4\,{\rm GHz}}<4\times10^{24}$\,W\,Hz$^{-1}$.

\begin{figure}[htbp!]
\plotone{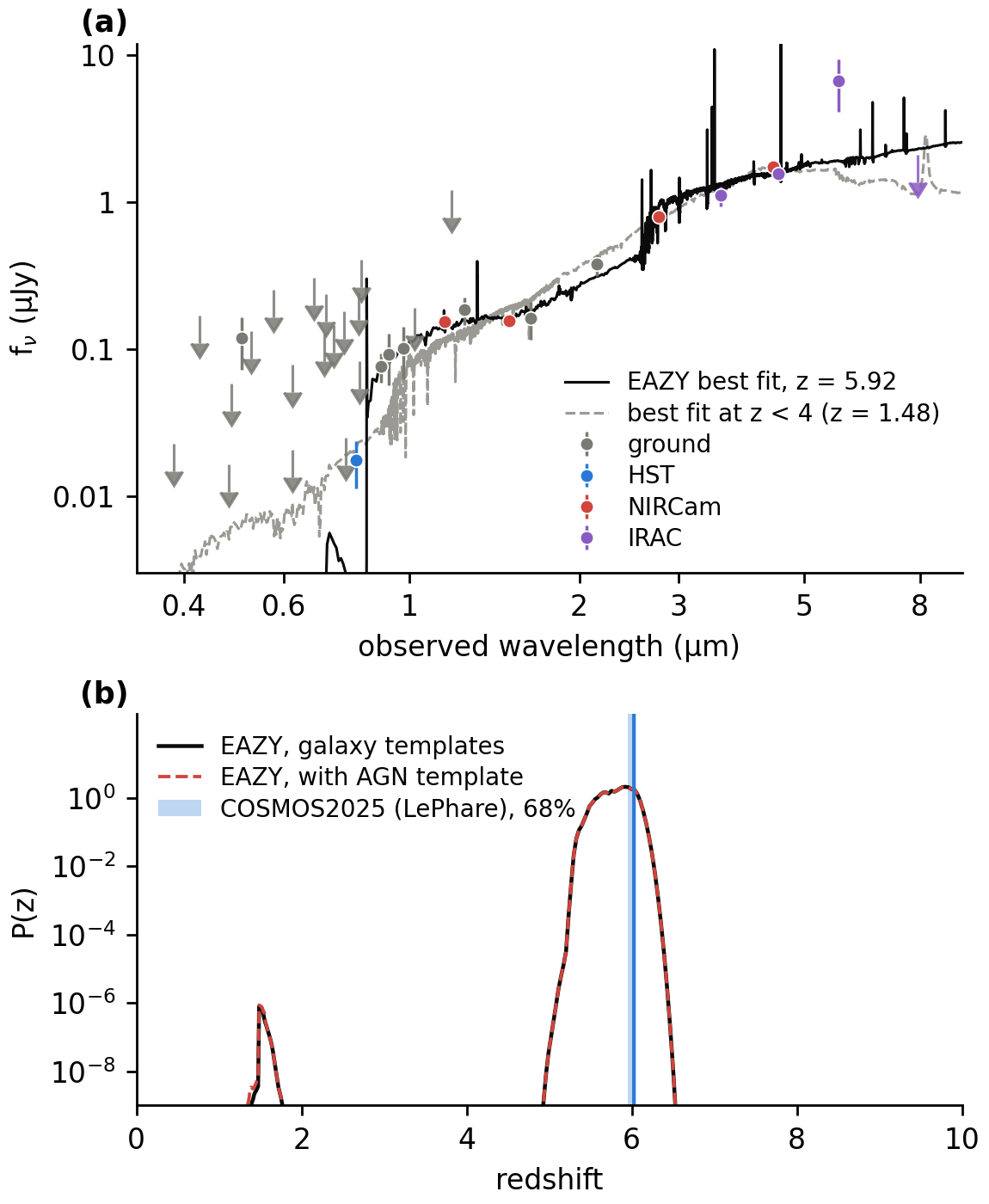}
\caption{Photometric redshift of ADRIANO. (a) COSMOS2025 model-fitting photometry in 35 bands (circles: S/N $>2$, colored by instrument; arrows: $2\sigma$ upper limits), with the best-fitting EAZY galaxy template at $z=5.92$ (black) and the best solution at $z<4$ ($z=1.48$; gray dashed). (b) Redshift probability distribution from EAZY with galaxy templates (black) and with an added AGN template (red dashed), and the COSMOS2025 LePhare redshift and its 68\% range (blue).\label{fig:photz}}
\end{figure}

\begin{deluxetable*}{lcclcc}[t!]
\tablecaption{Emission-line fluxes\label{tab:lines}}
\tablehead{\colhead{Line} & \colhead{Flux} & \colhead{S/N} & \colhead{Line} & \colhead{Flux} & \colhead{S/N}}
\startdata
\Ha, broad & $12.39\pm0.44$ & 28 & \oii\,$\lambda3727$ & $3.84\pm0.39$ & 9.9 \\
\Ha, narrow & $7.25\pm0.26$ & 27 & \neiii\,$\lambda3869$ & $1.27\pm0.41$ & 3.1 \\
\Hb, broad & $1.65\pm0.41$ & 4.1 & \ion{He}{1}\,$\lambda5876$ & $0.35\pm0.11$ & 3.1 \\
\Hb, narrow & $1.81\pm0.26$ & 7.0 & \ion{He}{2}\,$\lambda4686$ & $0.42\pm0.15$ & 2.8 \\
\oiii\,$\lambda5007$ & $15.94\pm0.26$ & 61 & \nev\,$\lambda3426$ & $<1.06$ & \nodata \\
\nii\,$\lambda6584$ & $2.09\pm0.29$ & 7.3 & \ion{Mg}{2}\,$\lambda2799$ & $<1.06$ & \nodata \\
\sii\,$\lambda\lambda6716,6731$ & $1.68\pm0.22$ & 7.7 & & & \\
\oi\,$\lambda6300$ & $0.52\pm0.11$ & 4.6 & & & \\
\enddata
\tablecomments{Observed fluxes in units of $10^{-18}$\,erg\,s$^{-1}$\,cm$^{-2}$, corrected for slit losses as a point source; upper limits are $3\sigma$. The narrow Balmer fluxes are corrected for stellar absorption (Section~\ref{sec:narrow}). At the PRISM resolution, \nii\ is partly blended with the broad \Ha\ wings, and \Hg\ with \oiii\,$\lambda4363$.}
\end{deluxetable*}

\begin{figure*}[t!]
\plotone{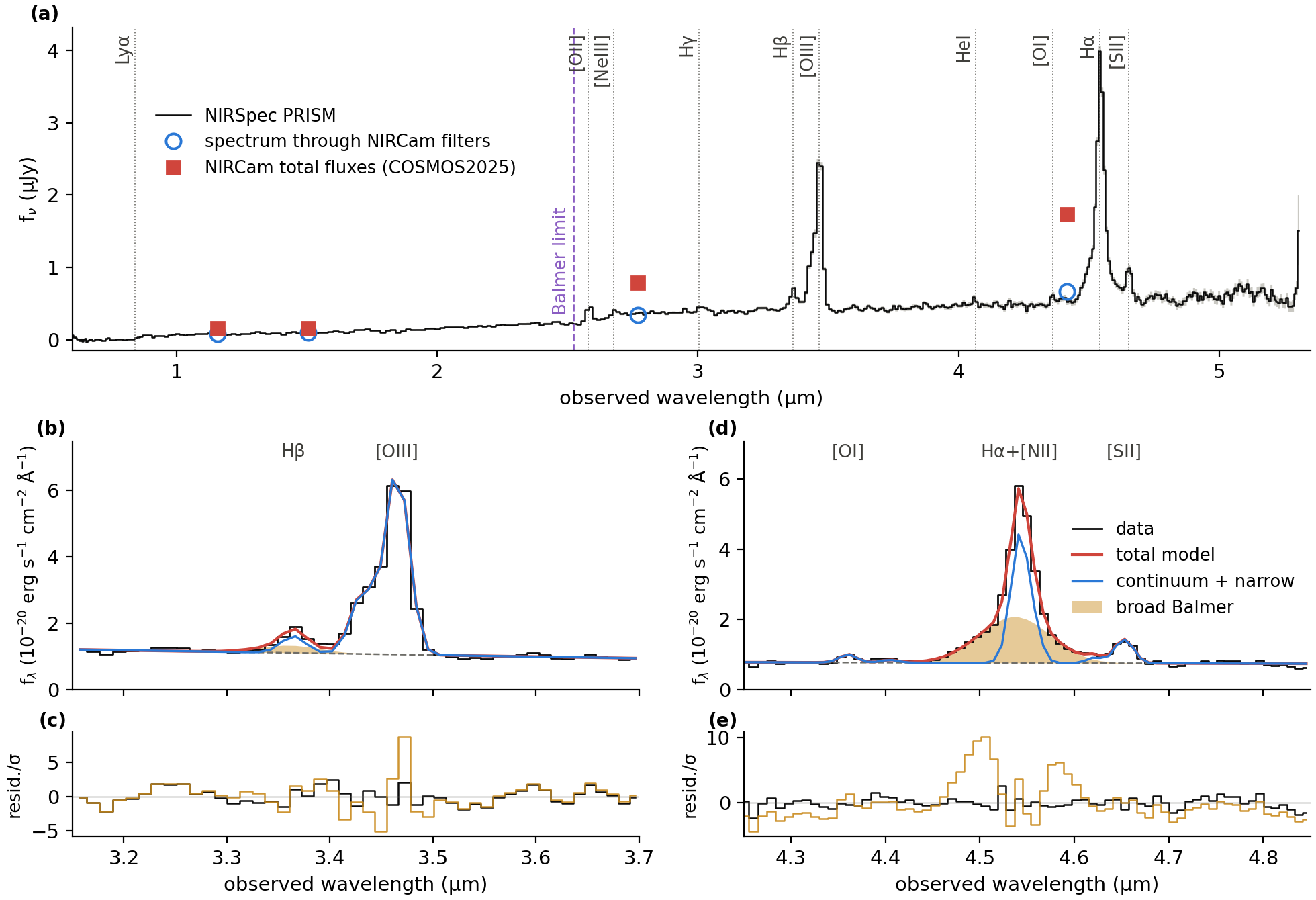}
\caption{NIRSpec PRISM spectrum of ADRIANO. (a) The spectrum (black; gray band: $1\sigma$) with the expected positions of the main emission lines at $z=\zspec$ (dotted) and of the Balmer limit (purple dashed); the NIRCam total fluxes (red squares) are 1.6--2.6 times the spectrum folded through the same filters (blue circles), as expected for an extended source corrected for slit losses as a point source. (b) and (d) Fits to the \Hb+\oiii\ and \Ha+\nii+\sii\ regions: data (black), total model (red), continuum plus narrow lines (blue), continuum (dashed) and the broad Balmer component (shaded). (c) and (e) Residuals in units of the noise for the fit with (black) and without (orange) the broad component.\label{fig:spec}}
\end{figure*}

\begin{figure*}[t!]
\plotone{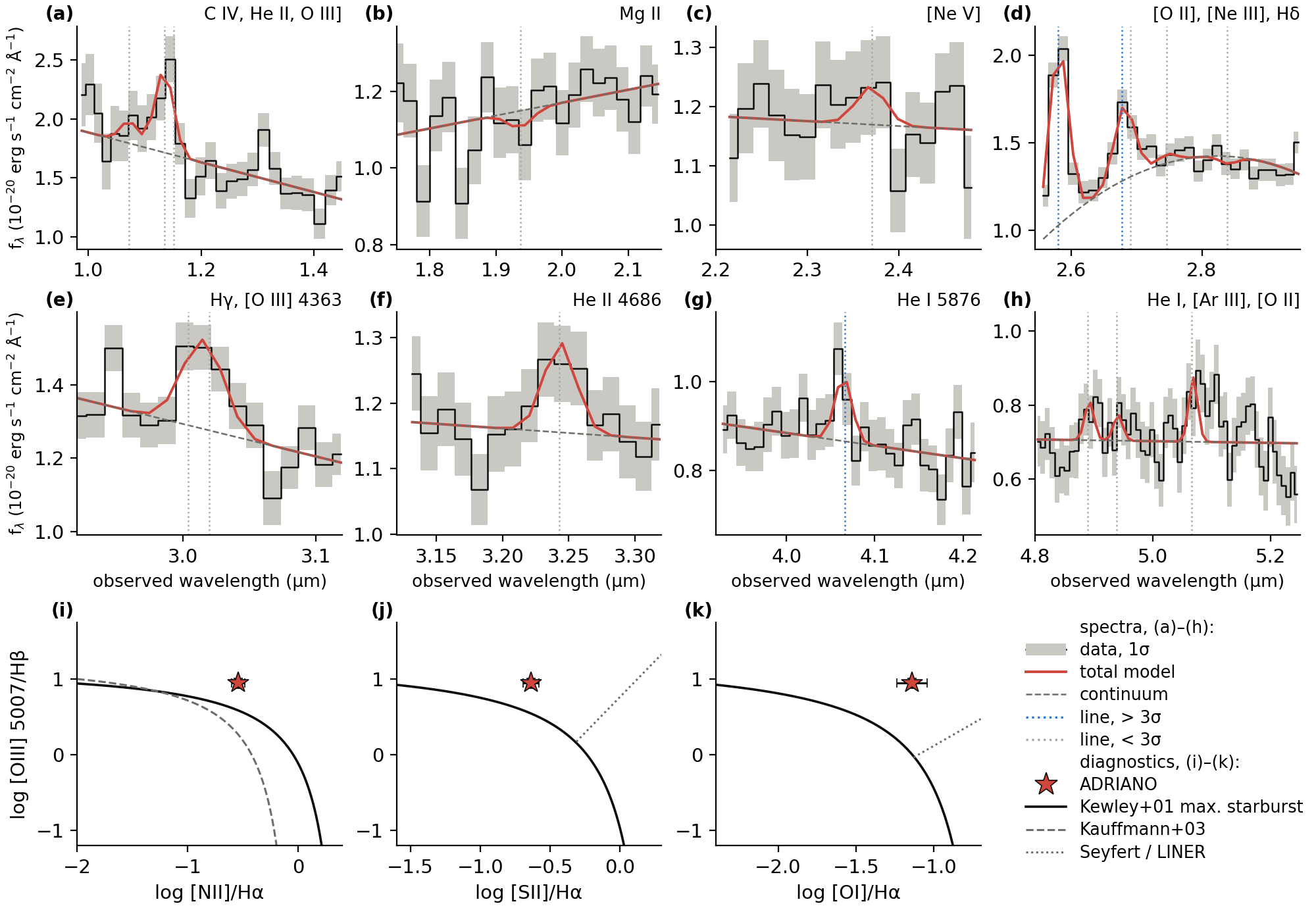}
\caption{Weaker lines and excitation diagnostics of ADRIANO. (a)--(h) Fits to the PRISM spectrum (black; gray band $1\sigma$) around \ion{C}{4}, \ion{He}{2}\,$\lambda1640$ and \ion{O}{3}]\,$\lambda1663$; \ion{Mg}{2}; \nev; \oii, \neiii, \ion{He}{1}+H8, \neiii+H$\epsilon$ and H$\delta$; \Hg\ and \oiii\,$\lambda4363$; \ion{He}{2}\,$\lambda4686$; \ion{He}{1}\,$\lambda5876$; and \ion{He}{1}\,$\lambda7065$, [\ion{Ar}{3}] and \oii\,$\lambda\lambda7320,7330$, with the total model (red) and continuum (dashed); dotted lines mark the line positions, blue for detections above $3\sigma$. (i)--(k) ADRIANO (star; the $1\sigma$ errors, 0.06--0.10\,dex, are comparable to the symbol size) in the $\oiii/\Hb$ versus \nii/\Ha, \sii/\Ha\ and \oi/\Ha\ diagrams, with the maximum-starburst lines of \citet{Kewley2001}, the \citet{Kauffmann2003} line, and the Seyfert--LINER divisions of \citet{Kewley2006}.\label{fig:lines}}
\end{figure*}

\subsection{Photometric redshift} \label{sec:photz}
Our refit of the 35-band COSMOS2025 photometry with EAZY \citep{Brammer2008} (Figure~\ref{fig:photz}) gives $z_{\rm phot}=5.83^{+0.17}_{-0.23}$, with a best-fit value of 5.92 with or without AGN templates, consistent with the COSMOS2025 value; the best solution at $z<4$ is worse by $\Delta\chi^2\approx23$--30, and one at the pre-JWST value of 3.05 by $\Delta\chi^2\approx80$. The earlier estimate was based on limited photometry: the source was undetected in the optical, only marginally detected in the $K$ band ($K=24.3\pm0.3$) and detected by IRAC. Its rest-frame UV continuum, at 25.7--26.7\,mag, was at or below the depth of the imaging then available, so the drop between the $i$ and $z$ bands that marks the Lyman break at $z\approx6$ could not be measured, and the available detections could also be fitted by a dusty galaxy at $z\approx3$. COSMOS2025 measures the deeper HSC and UltraVISTA images at the NIRCam position and adds the NIRCam bands, which detect the source in $z$, $J$, F115W and F150W and not at shorter wavelengths.

\subsection{NIRSpec spectroscopy} \label{sec:nirspec}
ADRIANO was observed with the NIRSpec \citep{Jakobsen2022} micro-shutter assembly and the PRISM/CLEAR disperser on 2026 May 1 by GO~7417 (PI C.~Casey), for 3808\,s in a three-shutter slitlet with three nod positions; the MSA target position is $0.01''$ from the COSMOS2025 position. Details of the observations and of the data reduction will be given by C.~M.~Casey et al.\ (in preparation). The 1D spectrum covers 0.6--5.3\,$\mu$m at a resolving power rising from $R\sim30$ at 1.2\,$\mu$m to $R\sim250$ at 4.6\,$\mu$m. Because the correction for slit losses assumes a point source, the NIRCam total fluxes of this extended source are 1.6--2.6 times the spectrum's synthetic photometry in the same bands. We used the spectrum as observed for the broad lines, which arise in an unresolved region, and model the wavelength-dependent slit losses of the stellar continuum in the SED fits (Section~\ref{sec:pipes}).

\section{The NIRSpec spectrum} \label{sec:spec}

\subsection{Redshift and line measurements} \label{sec:lines}
The PRISM spectrum (Figure~\ref{fig:spec}) shows the Lyman break at 0.84\,$\mu$m, a Balmer break at 2.52\,$\mu$m and strong \oii, \oiii, \Hb, \Ha, \nii, \sii\ and \oi\ emission. We fitted the \Hb+\oiii\ and \Ha+\nii+\sii+\oi\ regions jointly, with Gaussians integrated over each pixel at the instrumental resolution, a common redshift and linear continua; the narrow lines constrain the resolving power to $1.00\pm0.02$ times the value implied by the pixel sampling. The narrow lines give $z=5.9190\pm0.0004$ (statistical), consistent with the value of 5.9176 from the program team's reduction and with the photometric redshift (Section~\ref{sec:photz}); we adopt $z=\zspec$. The line fluxes are listed in Table~\ref{tab:lines}.

\begin{figure*}[t!]
\plotone{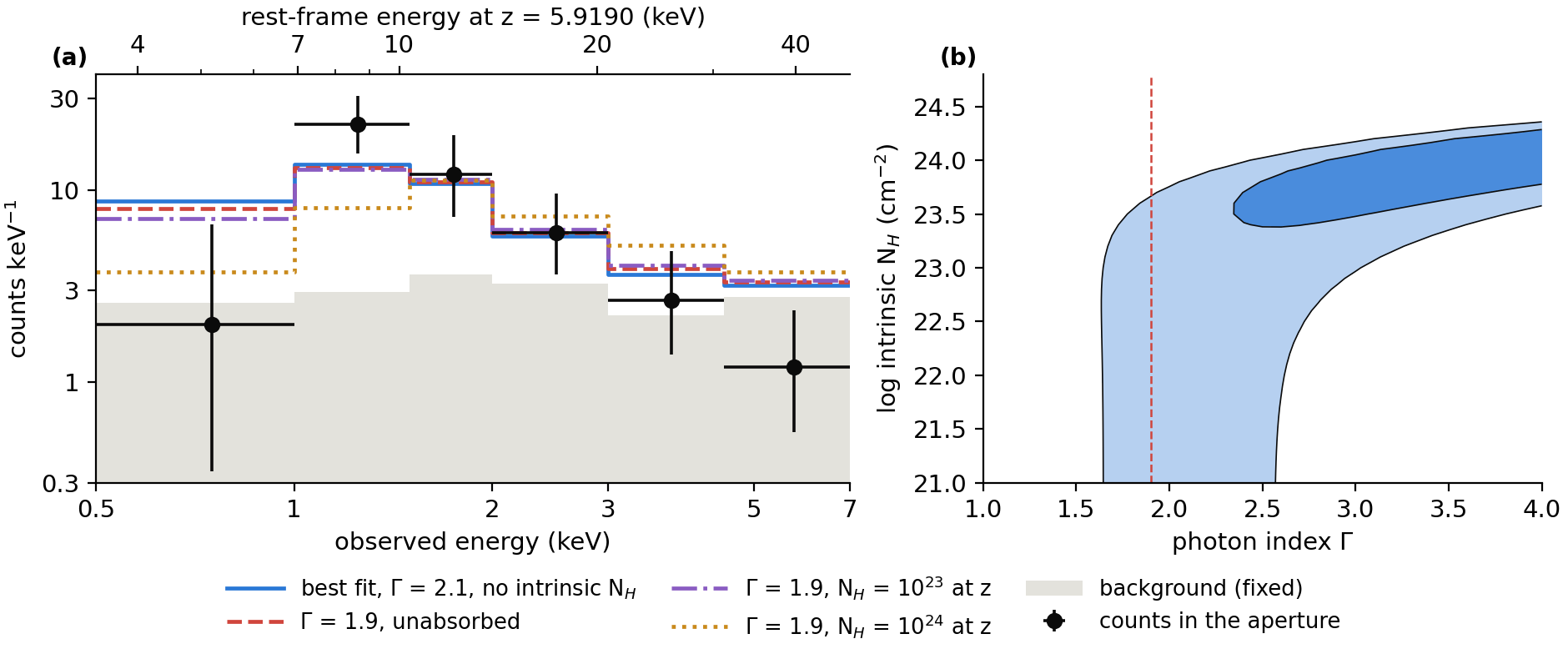}
\caption{Chandra spectrum of ADRIANO. (a) Counts per keV in the aperture in 340\,ks from 16 ACIS-I observations (points with $1\sigma$ Poisson errors; 31 photons, 18.1 expected from the background), with the background expected in the aperture (gray) and four models added to it, each normalized by its own fit: the best power law without intrinsic absorption ($\Gamma=2.1$, blue), $\Gamma=1.9$ unabsorbed (red dashed), and $\Gamma=1.9$ behind $N_{\rm H}=10^{23}$ (purple dash-dotted) and $10^{24}$\,cm$^{-2}$ (orange dotted) at $z=\zspec$. The top axis gives rest-frame energy. (b) Confidence regions (68\% and 90\% for two parameters) in photon index and intrinsic column; the dashed line marks $\Gamma=1.9$. Without intrinsic absorption $\Gamma=2.1$ (1.3--3.0, 90\%); for $\Gamma=1.9$, $N_{\rm H}<6.3\times10^{23}$\,cm$^{-2}$ (90\%).\label{fig:xspec}}
\end{figure*}

\subsection{Broad Balmer lines} \label{sec:broad}
Narrow lines alone leave residuals of up to $10\sigma$ on both sides of \Ha\ (Figure~\ref{fig:spec}); a broad Balmer component with a common width and velocity lowers $\chi^2$ from 792 to 107 for 116 pixels ($\Delta{\rm BIC}=667$). The broad \Ha\ line has ${\rm FWHM}=5670\pm260$\,km\,s$^{-1}$ (4830\,km\,s$^{-1}$ if the resolving power were 1.5 times higher), a velocity offset of $-350\pm80$\,km\,s$^{-1}$ and a rest-frame equivalent width of 240\,\AA. Broad \Hb\ is detected at $4\sigma$, and \ion{Mg}{2} is not detected.

The broad Balmer decrement, \Ha/\Hb\ $=7.5$, compared with an intrinsic value of $\approx3.1$, implies $E(B-V)=0.90$ ($A_V\approx2.8$) toward the broad-line region for a \citet{Cardelli1989} curve. A strong broad \Ha\ line with a weak broad \Hb\ line defines a type 1.8--1.9 AGN \citep{Osterbrock1981}. With this reddening the broad \ion{Mg}{2} line should be suppressed about 15 times more than \Ha, consistent with its non-detection, and the rest-frame UV continuum is dominated by the host.

\subsection{Narrow-line excitation} \label{sec:narrow}
The narrow lines are predominantly excited by the AGN. With $\log(\oiii/\Hb)=0.95\pm0.06$ and $\log(\nii/\Ha)=-0.54\pm0.06$, $\log(\sii/\Ha)=-0.64\pm0.06$ and $\log(\oi/\Ha)=-1.14\pm0.10$ (statistical errors), ADRIANO lies 0.36, 0.40 and 0.94\,dex above the maximum-starburst lines of \citet{Kewley2001} and on the Seyfert side of the \citet{Kewley2006} classification (Figure~\ref{fig:lines}). The \oi\ diagnostic is the most robust here, because \oi\ is well separated from \Ha\ at the PRISM resolution. These ratios use narrow Balmer fluxes corrected for the stellar Balmer absorption of the young host: the stellar models of Section~\ref{sec:pipes} have absorption equivalent widths of 7--8\,\AA\ at \Hb\ and $\approx5$\,\AA\ at \Ha\ at the PRISM resolution, against $\approx26$\,\AA\ for the narrow \Hb\ emission, and refitting the lines with the continuum shape of these models raises the narrow \Hb\ flux by 21\% and the narrow \Ha\ flux by 2\%. The data alone do not distinguish this continuum from a linear one ($\Delta\chi^2\approx3$), so the correction rests on the host model; the broad-line fluxes change by $\le5\%$, and the broad decrement becomes 7.2. The corrected narrow Balmer decrement, $4.0\pm0.5$, gives $E(B-V)=0.34^{+0.13}_{-0.14}$ ($A_V\approx1.1$) for the narrow-line gas, or 0.26 for the intrinsic ratio of 3.1 adopted for the broad lines; without the correction it would be 4.8 ($E(B-V)=0.52$). The decrement does not depend on the profile assumed for the broad lines (Gaussian, Lorentzian, or two Gaussians). Corrected for this reddening, $\oiii/\oii=2.8$ and $\neiii/\oii=0.32$, a moderate ionization; \nev\ is not detected, and \ion{He}{2}\,$\lambda4686$ is tentative ($2.8\sigma$, \ion{He}{2}/\Hb\ $\approx0.25$).

\section{X-ray spectrum} \label{sec:xspec}
\begin{figure*}[t!]
\plotone{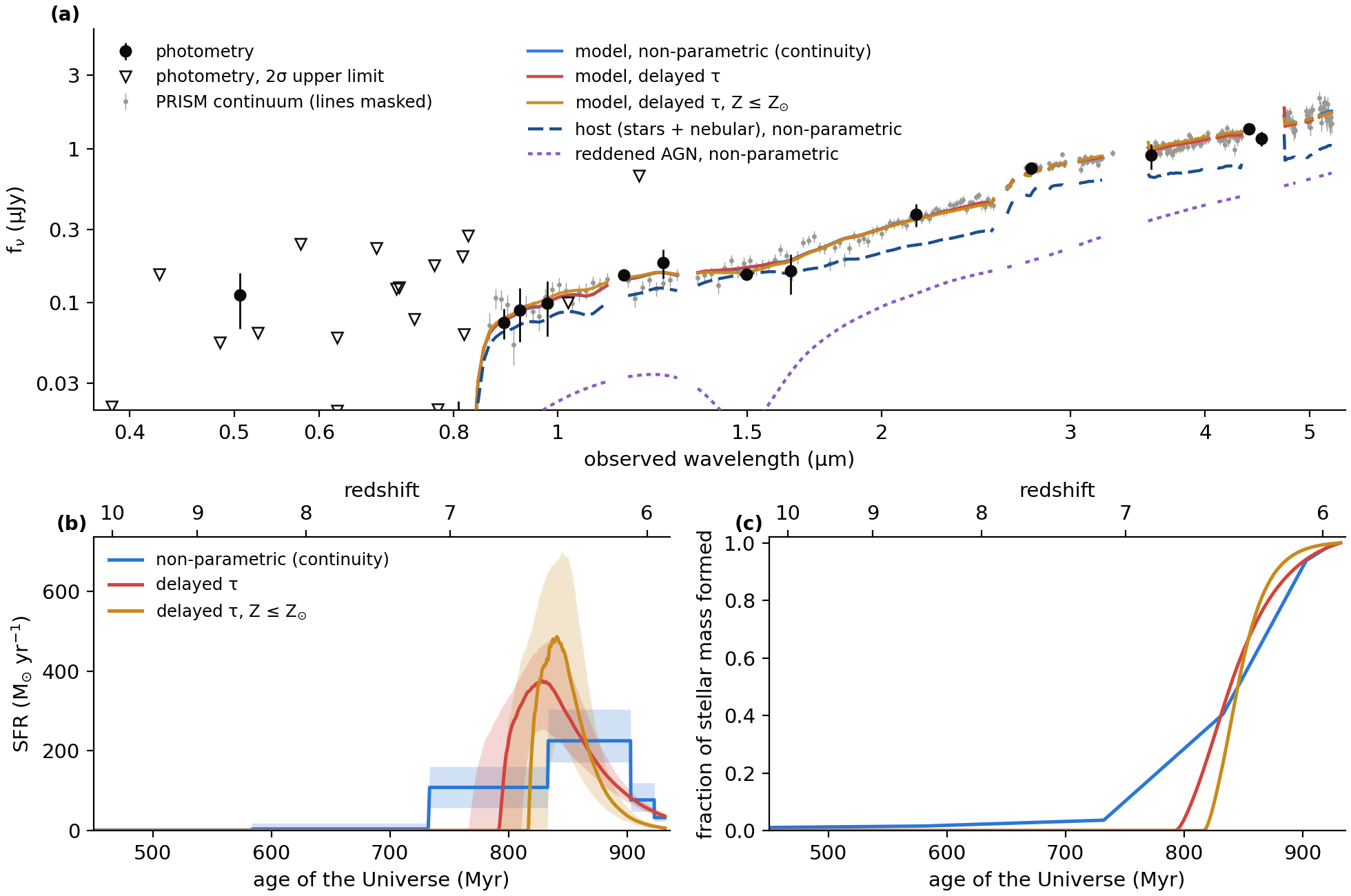}
\caption{Joint model of the PRISM continuum and photometry of ADRIANO. (a) Photometry (circles; F277W, F444W and IRAC 3.6 and 4.5\,$\mu$m corrected for emission lines; triangles: $2\sigma$ upper limits for bands with S/N $<2$) and the PRISM continuum redward of Ly$\alpha$ with emission lines masked, multiplied by the fitted slit-loss polynomial (gray), with the median models at the PRISM resolution for the non-parametric (blue), delayed-$\tau$ (red) and solar-capped delayed-$\tau$ (orange) star-formation histories. The dashed and dotted lines split the non-parametric model into the host (stars and nebular emission) and the reddened AGN power law; the dip of the AGN component near 1.5\,$\mu$m is the 2175\,\AA\ feature of the \citet{Cardelli1989} extinction curve. (b) Star-formation histories (median and 68\% range) against the age of the Universe; the top axis gives redshift. (c) Fraction of the stellar mass formed by each time.\label{fig:pipes}}
\end{figure*}

We fitted the 31 photons in the aperture (0.5--7\,keV), of which 18.1 are expected from the background ($\approx13$ net counts), with the Cash statistic \citep{Cash1979}, holding the background at its annulus estimate and using responses for the appropriate Chandra cycle and off-axis angle, scaled to each observation's exposure. The model is a power law absorbed by the Galactic column ($1.7\times10^{20}$\,cm$^{-2}$) and by intrinsic gas at $z=\zspec$, with the photoelectric cross sections of \citet{MorrisonMcCammon1983} and Compton scattering. With so few counts, the spectral shape is only weakly constrained; Figure~\ref{fig:xspec}b shows the confidence regions for the photon index and the intrinsic column density. Without intrinsic absorption, the best-fitting photon index is $\Gamma=2.1$ (1.3--3.0 at 90\%); for $\Gamma=1.9$, the intrinsic column is $N_{\rm H}<6.3\times10^{23}$\,cm$^{-2}$ (90\%), and a Compton-thick column is excluded at $>99\%$. For $\Gamma=1.9$ and no intrinsic absorption, the observed 0.5--2\,keV flux is $3.5\times10^{-16}$\,erg\,s$^{-1}$\,cm$^{-2}$, consistent with the Chandra COSMOS Legacy catalog \citep{Civano2016}, and the rest-frame 2--10\,keV luminosity is $L_{2-10}=1.6\times10^{44}$\,erg\,s$^{-1}$.

\section{Host galaxy} \label{sec:host}

\subsection{Stellar population and AGN continuum} \label{sec:pipes}
We modeled the PRISM continuum, with every emission line masked, together with the photometry, using Bagpipes \citep{Carnall2018,Carnall2019}. The photometry includes the IRAC 3.6 and 4.5\,$\mu$m bands and excludes the shallower 5.8 and 8.0\,$\mu$m bands; the F277W, F444W, 3.6 and 4.5\,$\mu$m fluxes were corrected for the emission lines measured in the spectrum (5, 22, 18 and 25\% of the band flux, respectively; the IRAC bands contain \oiii+\Hb\ and \Ha). The model combines \citet{BruzualCharlot2003} stellar populations with \citet{Calzetti2000} attenuation and nebular continuum, an AGN power law with its own attenuation \citep{Cardelli1989} constrained by the broad Balmer decrement (Section~\ref{sec:broad}), a second-order polynomial for the slit losses of the spectrum, and a scaling of its uncertainties. We used a non-parametric star-formation history with the continuity prior \citep{Leja2019}, a delayed-$\tau$ history, and a delayed-$\tau$ history with the metallicity restricted to $Z\le Z_\odot$ (Figure~\ref{fig:pipes}).

\begin{figure*}[t!]
\plotone{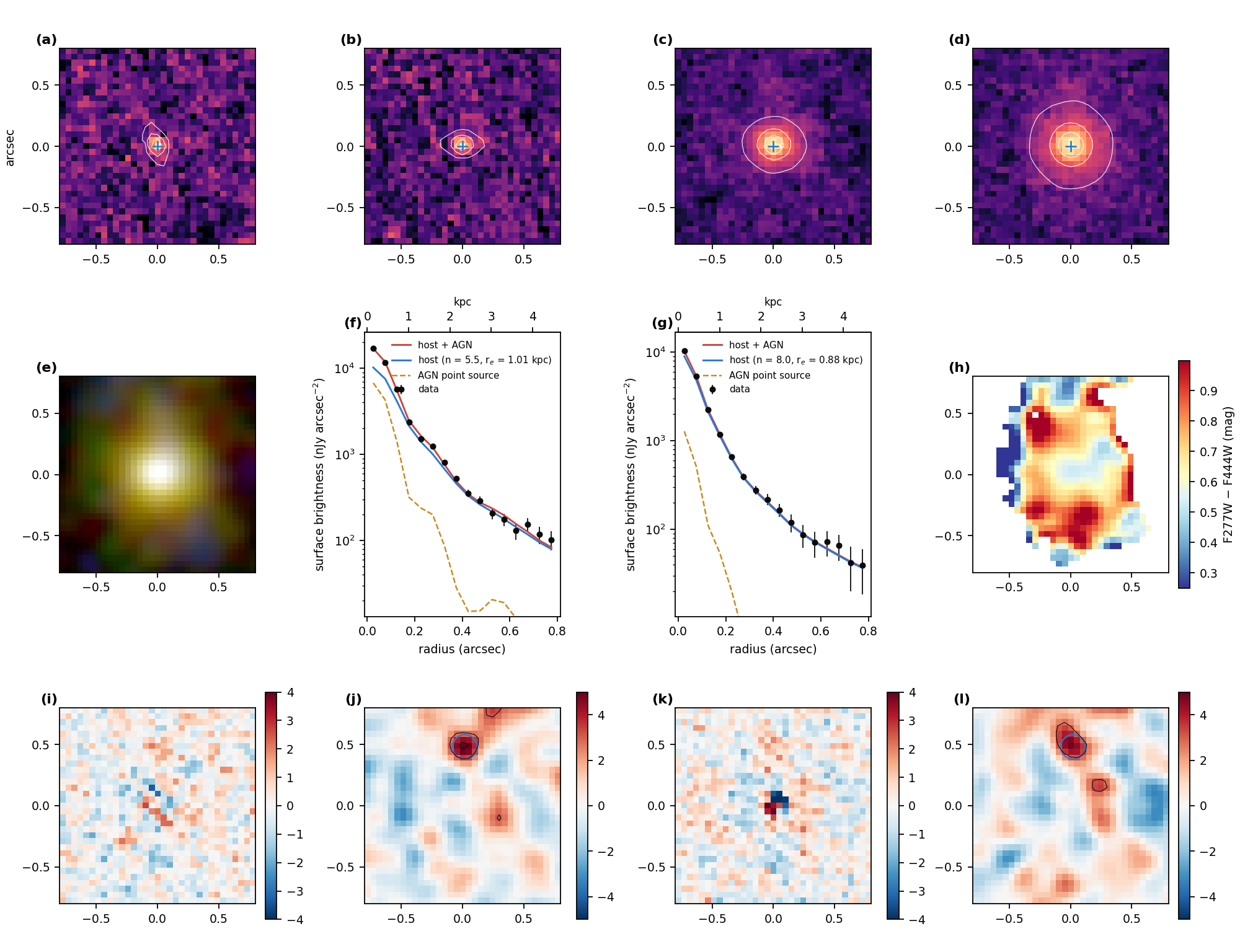}
\caption{The host of ADRIANO after removing the AGN point source implied by the spectrum ($1.6''\times1.6''$; $1''=5.75$\,kpc). (a)--(d) F115W, F150W, F277W and F444W with the point source subtracted (0\%, 0\%, 5\% and 18\% of the light), asinh stretch, with contours of the best-fitting S\'ersic model at 5, 20 and 50\% of its peak; the cross marks the fitted center. (e) Color composite (red F444W, green F277W, blue F150W) of the point-source-subtracted images brought to a common resolution, each scaled to its noise. (f) and (g) Surface-brightness profiles in F444W and F277W: data, host + AGN model, host and point source. (h) F277W$-$F444W color of the point-source-subtracted images where both have S/N $>3$. (i) and (k) Difference between the point-source-subtracted image and its $180^\circ$ rotation in F444W and F277W, in units of the noise. (j) and (l) Residuals after subtracting host and point source in F444W and F277W, smoothed with a Gaussian of 1.5 pixels and in units of their noise, with contours at 3 and $5\sigma$; the circle marks the knot $0.48''$ north.\label{fig:host}}
\end{figure*}

The fits give $\log(M_*/\msun)=10.3$--10.4 for all three histories; the photometry-only COSMOS2025 value, $\log(M_*/\msun)=10.75$, was obtained by fitting the red continuum with the oldest stellar population allowed at that redshift. Because the slit-loss polynomial rescales the whole model, including the unresolved AGN, these fits assign 39--42\% of the line-free F444W continuum to the AGN, whereas the image decomposition allows $\lesssim20\%$ (Section~\ref{sec:morph}); the stellar light in the reddest bands, and hence $M_*$, may therefore be underestimated by up to $\approx0.15$\,dex, which would lower $M_{\rm BH}/M_*$ to $\approx2\%$. All three models place half of the stellar mass assembly within the 90--100\,Myr preceding observation, with burst star-formation rates of approximately 100--250\,$\msun$\,yr$^{-1}$. They assign $\lesssim12\%$ of the mass to populations older than 200\,Myr, although a faint older population could be outshone by younger stars. In these fits, the Balmer break is produced mainly by stars of age $\sim100$\,Myr.

The present star-formation rate depends on the model: 33--41\,$\msun$\,yr$^{-1}$ for the high-metallicity solutions, which push against the upper metallicity bound of the models, and 8\,$\msun$\,yr$^{-1}$ for the solar-capped one, which fits the photometry better. The narrow \Ha\ line, which is excited mainly by the AGN (Section~\ref{sec:narrow}), gives a dust-corrected upper limit of 34\,$\msun$\,yr$^{-1}$ for the flux in the shutter, or $\approx90\,\msun$\,yr$^{-1}$ if the line emission is as extended as the stellar continuum. The stellar attenuation, $A_V\approx1.0$--1.2 or $E(B-V)\approx0.25$--0.30, is similar to the reddening of the narrow-line gas ($E(B-V)\approx0.26$--0.34; Section~\ref{sec:narrow}), as expected if the stars and the gas ionized by the AGN lie behind the same host-scale dust; the extra reddening of the gas in star-forming regions \citep{Calzetti2000} need not apply to the narrow-line region. The best-fitting AGN continuum has $A_V\approx1.2$--1.4, less than the 2.8 measured on the broad lines, suggesting that some AGN light escapes with less extinction, for example by scattering; for a Galactic gas-to-dust ratio, this extinction corresponds to $N_{\rm H}\approx(2$--$3)\times10^{21}$\,cm$^{-2}$, far below the X-ray limit (Section~\ref{sec:absorb}). The models predict 4--5\,$\mu$Jy at 24\,$\mu$m and 0.7--1.0\,mJy at 850\,$\mu$m, well below the limits of Section~\ref{sec:nircam}.

\subsection{Morphology} \label{sec:morph}
To isolate the host, we fitted the NIRCam images with a S\'ersic profile and a point source, both convolved with empirical PSFs built from isolated, unsaturated stars in the same mosaics, fixing the point-source flux to the AGN contribution implied by the spectrum: the broad \Ha\ line plus a power-law continuum normalized to the 5100\,\AA\ luminosity that corresponds to the dust-corrected broad \Ha\ luminosity \citep{GreeneHo2005}, reddened by the broad-line extinction. This contribution is 294\,nJy (18\%) in F444W, 37\,nJy (5\%) in F277W and negligible at shorter wavelengths; a point source twice as bright is excluded ($\Delta\chi^2=33$ in F444W). The host is compact, concentrated and round: in F444W (rest frame 6400\,\AA) $n=5.5\pm1.0$, $r_e=1.0\pm0.2$\,kpc and $b/a=0.95\pm0.04$; in F277W (4000\,\AA) the concentration reaches the upper bound of the fit ($n=8$), $r_e=0.9\pm0.3$\,kpc and $b/a=0.69\pm0.05$ (Figure~\ref{fig:host}). The radial profiles are reproduced out to $0.8''$ (4.6\,kpc) in both bands. The stellar surface density within $r_e$ is $\Sigma_e=M_*/(2\pi r_e^2)\approx10^{9.4-9.6}\,\msun$\,kpc$^{-2}$, comparable to the densest quiescent galaxies at cosmic noon. The rest-frame UV light is much more compact ($r_e\approx0.16$\,kpc for an exponential profile; barely resolved), as expected if part of the AGN light escapes with less extinction (Section~\ref{sec:pipes}). There are no tidal features and no companion at the same redshift; the only significant structure in the residual maps is a faint knot $0.48''$ (2.8\,kpc) to the north, detected in F277W ($8.4\pm2.0$\,nJy) and F444W ($13.6\pm2.3$\,nJy) and not in F115W, which contains $\sim1\%$ of the host light. If at the same redshift, it would be a satellite in a $\sim$1:100 minor merger but we cannot exclude a chance contamination.

\section{The black hole} \label{sec:bh}

\subsection{Mass} \label{sec:mbh}
We estimated the black-hole mass from the broad \Ha\ line with the single-epoch calibrations of \citet{GreeneHo2005} and \citet{Reines2013}, correcting the line luminosity for the reddening measured from the broad Balmer decrement. This gives $\log(M_{\rm BH}/\msun)=8.73$ and 8.90, respectively; we adopt their mean, $\log(M_{\rm BH}/\msun)=8.8\pm0.2$, where the uncertainty combines the errors on the line width and on the reddening correction, which is dominated by the broad \Hb\ flux, with the difference between the two calibrations. Without the reddening correction the mass is $10^{8.2-8.5}\,\msun$, and scaling the line flux to the NIRCam photometry, which overcorrects the slit losses of an unresolved region, raises it to $10^{9.0-9.1}\,\msun$; the systematic uncertainty of single-epoch masses is $\sim0.3$--0.4\,dex in addition.

\subsection{Bolometric luminosity and Eddington ratio} \label{sec:lbol}
The continuum luminosity implied by the broad \Ha\ luminosity \citep{GreeneHo2005} and the bolometric correction of \citet{Richards2006} give $L_{\rm bol}\approx5.9\times10^{45}$\,erg\,s$^{-1}$ and an Eddington ratio $\lambda_{\rm Edd}\approx0.07$ (0.03--0.12 for the flux and reddening treatments above). Two estimates that do not depend on the broad-line reddening give somewhat lower values. The AGN continuum of the joint fit to the spectrum and photometry (Section~\ref{sec:pipes}), which is less attenuated than the broad lines ($A_V\approx1.2$--1.4), corresponds to $\lambda L_{5100}\approx1.8\times10^{44}$\,erg\,s$^{-1}$ once the slit-loss scaling, which applies to the extended host but not to the unresolved nucleus, is removed, and to $L_{\rm bol}\approx(1.8$--$2.6)\times10^{45}$\,erg\,s$^{-1}$ with the corrections of \citet{Richards2006} and \citet{Netzer2019}. The bolometric luminosity derived from the X-ray luminosity with the bolometric correction of \citet{Duras2020} is $(3$--$6)\times10^{45}$\,erg\,s$^{-1}$, where the range reflects the absorption correction for intrinsic columns from zero to the best-fitting value for $\Gamma=1.9$, $1.6\times10^{23}$\,cm$^{-2}$ (Section~\ref{sec:xspec}). The three estimates agree within a factor of 3 and imply $\lambda_{\rm Edd}\approx0.02$--0.07; we adopt $\lambda_{\rm Edd}=0.07\pm0.05$, which spans all the estimates.

\subsection{X-ray emission and absorption} \label{sec:absorb}
ADRIANO is not X-ray weak. Its ratio $L_{\rm bol}/L_{2-10}\approx37$ is close to the value of $\approx27$ expected at this luminosity \citep{Duras2020}, and lies between 6 and 84 for the range of $L_{\rm bol}$ estimates of Section~\ref{sec:lbol}. Its ratio of X-ray to observed \oiii\ luminosity, $\log(L_{2-10}/L_{\rm [OIII]})=1.4$, is typical of unobscured Seyfert galaxies and far from the values of Compton-thick sources \citep{Heckman2005}. Most broad-line AGN found by JWST at similar redshifts are instead X-ray weak \citep{Yue2024,Maiolino2025}; we compare them with ADRIANO in Section~\ref{sec:xweak}.

The gas column is not measured directly, but the dust and the X-rays bound it. For a Galactic gas-to-dust ratio, the reddening corresponds to $N_{\rm H}\approx(5$--$6)\times10^{21}$\,cm$^{-2}$ for the broad lines, $\approx(2$--$3)\times10^{21}$\,cm$^{-2}$ for the AGN continuum of the joint fit (Section~\ref{sec:pipes}) and $\approx2\times10^{21}$\,cm$^{-2}$ for the narrow lines; because the stars and the narrow-line gas both have $E(B-V)\approx0.3$, about two-thirds of the broad-line reddening arises within the narrow-line region. Columns of this size barely absorb the observed 0.5--2\,keV band, which samples rest-frame 3.5--14\,keV. The X-ray spectrum gives $N_{\rm H}<6.3\times10^{23}$\,cm$^{-2}$ (Section~\ref{sec:xspec}), so the gas-to-dust ratio along the line of sight is at most $\approx120$ times the Galactic value, which includes the range found in AGN \citep[3--100;][]{Maiolino2001}. Finally, if ADRIANO follows the bolometric correction of \citet{Duras2020} with the \Ha-based $L_{\rm bol}$, the observed $L_{2-10}$ implies an indicative $N_{\rm H}\approx1.4\times10^{23}$\,cm$^{-2}$. These constraints point to a Compton-thin absorber.

\section{Discussion} \label{sec:disc}

\subsection{An X-ray-normal, reddened type~1 AGN at $z\approx6$} \label{sec:xnormal}
Table~\ref{tab:props} summarizes the properties of ADRIANO. It resembles the dust-reddened type~1 quasars known at lower redshift \citep[e.g.,][]{Glikman2012}, at about a tenth of their luminosity, and its X-ray slope and Eddington ratio are those of normal type~1 AGN: the $\Gamma$--$\lambda_{\rm Edd}$ relations of \citet{Shemmer2008} and \citet{Brightman2013} predict $\Gamma\approx1.6$--1.9 at $\lambda_{\rm Edd}=0.02$--0.07, within the 90\% range of the measured $\Gamma=2.1$ (1.3--3.0). It differs from most JWST broad-line AGN at $z\sim5$--7: it is not X-ray weak (Section~\ref{sec:absorb}), and it is not a little red dot. Its rest-frame optical continuum declines with wavelength ($\beta_{\rm opt}\approx-0.75$ in $f_\lambda$ between F277W and F444W once the emission lines are removed, and $-0.3$ with them; COSMOS-Web has no F356W), whereas little red dots have $\beta_{\rm opt}>0$ \citep{Kocevski2024}, and its F277W$-$F444W color, 0.86\,mag, is bluer than the limit of 1.0\,mag of the V-shape selection of \citet{Greene2024}; its host is resolved ($r_e\approx1$\,kpc, or $0.17''$); and the AGN contributes $\lesssim20\%$ of the rest-frame optical light (Section~\ref{sec:morph}), so AGN light does not dominate the stellar-mass estimate. It is the highest-redshift spectroscopically confirmed X-ray source in COSMOS (previously $z=5.3$; \citealt{Capak2011}) and the highest-redshift serendipitously X-ray-selected AGN with a spectroscopic redshift: the X-ray sources known at higher redshift are optically selected quasars detected in wide-area surveys and the JWST-selected galaxies UHZ1 and GHZ9 (Section~\ref{sec:intro}). One source in the $\sim0.5$\,deg$^2$ COSMOS-Web area at $5.5<z<6.5$ implies $\sim2\times10^{-7}$\,Mpc$^{-3}$ (68\% Poisson range $0.4$--$7\times10^{-7}$) for $L_{2-10}\gtrsim10^{44}$\,erg\,s$^{-1}$. This is a lower limit, because ADRIANO lies at the local X-ray detection limit (Section~\ref{sec:chandra}), below the 20\% completeness flux of COSMOS-Legacy, and not all X-ray sources have spectra. It is consistent with the X-ray luminosity function of \citet{Vito2018}, whose fit gives $\approx5\times10^{-7}$\,Mpc$^{-3}$ for $44\le\log L_{2-10}<45$ at $z\approx5.9$, and it is $\sim50$ times below the space density of the JWST broad-line AGN and little red dots at $z\approx5$--6, $\sim10^{-5}$\,Mpc$^{-3}$ \citep{Matthee2024,Greene2024}, most of which are less luminous.

\begin{deluxetable}{lc}[htbp!]
\tablecaption{Properties of ADRIANO\label{tab:props}}
\tablehead{\colhead{Quantity} & \colhead{Value}}
\startdata
RA, Dec (J2000) & 09:59:33.469, +01:57:57.89 \\
$z_{\rm spec}$ & $5.9190\pm0.0004$ \\
F444W & $23.46$ \\
$L_{2-10}$ (erg\,s$^{-1}$) & $1.6\times10^{44}$ \\
$\Gamma$ ($N_{\rm H}=0$) & $2.1\pm0.5$ \\
$N_{\rm H}$ (cm$^{-2}$, $\Gamma=1.9$) & $<6.3\times10^{23}$ \\
FWHM(\Ha, broad) (km\,s$^{-1}$) & $5670\pm260$ \\
$E(B-V)$, broad / narrow lines & 0.90 / 0.34 \\
$\log M_{\rm BH}/\msun$ & $8.8\pm0.2$ (8.2--9.1) \\
$L_{\rm bol}$ (erg\,s$^{-1}$) & $5.9\times10^{45}$ \\
$\lambda_{\rm Edd}$ & $0.07\pm0.05$ \\
$\log M_*/\msun$ & 10.3--10.4 \\
$t_{50}$ (Myr before observation) & 90--100 \\
SFR, last 10\,Myr ($\msun$\,yr$^{-1}$) & 8--41 \\
$r_e$ (F444W, kpc) & $1.0\pm0.2$ \\
S\'ersic $n$ (F444W) & $5.5\pm1.0$ \\
$M_{\rm BH}/M_*$ & 0.029 (0.007--0.07) \\
\enddata
\tablecomments{$t_{50}$: look-back time at which half of the stellar mass had formed. Ranges for $M_*$, $t_{50}$ and the SFR span the three star-formation histories; for $M_{\rm BH}$ and $\lambda_{\rm Edd}$ they span the dust and slit-loss treatments of the broad \Ha\ flux.}
\end{deluxetable}

\subsection{Comparison with the X-ray-weak JWST broad-line AGN at $z>4$} \label{sec:xweak}
The broad-line AGN discovered by JWST in the GOODS fields \citep{Giavalisco2004}, such as those of \citet{Maiolino2024}, \citet{Matthee2024} and \citet{Kocevski2024}, are almost all undetected in the deepest Chandra data \citep{Luo2017,Yue2024,Ananna2024}; with $L_{\rm bol}$ from the dust-corrected broad \Ha\ luminosity \citep{SternLaor2012}, \citet{Maiolino2025} find that the broad-line AGN at $z>4$ lie on average more than two orders of magnitude above the $L_{\rm bol}/L_{2-10}$ relation of \citet{Duras2020}. They favor Compton-thick, nearly dust-free gas with a covering factor close to unity, plausibly broad-line clouds, as suggested by broad \Ha\ equivalent widths about 2.6 times those of local AGN, the absence of outflows and unusual narrow-line ratios, with a possible contribution from steep, NLSy1-like spectra. Super-Eddington accretion could instead make these AGN intrinsically X-ray weak, most strongly at 1.4--4 times the Eddington rate \citep{Lambrides2026,PacucciNarayan2024}, with soft and strongly variable X-ray emission from a warm corona \citep{Inayoshi2025PASJ}. Super-Eddington accretion is not always accompanied by X-ray weakness, however: LID-568, a Chandra COSMOS Legacy source at $z=3.97$ that is undetected in the optical and near-infrared, accretes above the Eddington rate ($\lambda_{\rm Edd}\approx4$ from \Ha\ alone, $\approx40$ with the X-ray-based $L_{\rm bol}$) and is X-ray luminous, with an absorption-corrected $L_{2-10}\approx6\times10^{44}$\,erg\,s$^{-1}$ \citep{Suh2025}.

Using the same relation ($L_{\rm bol}=130\,L_{\rm H\alpha}$), ADRIANO has $L_{\rm bol}/L_{2-10}=32$, within 0.1\,dex of the \citet{Duras2020} relation (within $\pm0.6$\,dex for all our flux and dust treatments); matching the JWST broad-line AGN would require an X-ray luminosity 80 times lower, $L_{2-10}\approx2\times10^{42}$\,erg\,s$^{-1}$. The estimator therefore returns a normal ratio for a normal source at $z\approx6$, and the deficit of the JWST population is unlikely to be an artifact of it, unless broad \Ha\ is enhanced relative to $L_{\rm bol}$ specifically in little red dots.

ADRIANO also differs in each property invoked to explain the X-ray weakness. Its broad lines are equally reddened ($A_V\approx2.8$), yet within the adopted absorbed power-law model its line of sight is Compton thin (a Compton-thick column is excluded at $>99\%$ for $\Gamma=1.9$), and its spectrum is consistent with a soft power law ($\Gamma=2.1$, 1.3--3.0 at 90\% without intrinsic absorption) rather than with the reflection-dominated spectra of the Compton-thick detections of \citet{Maiolino2025}; its broad \Ha\ equivalent width (240\,\AA, against a JWST median of 570\,\AA) is typical of local AGN, although its host dilutes the continuum; its narrow lines are Seyfert-like, so ionizing photons reach the narrow-line region; it accretes at $\lambda_{\rm Edd}\approx0.07$ onto a $10^{8.8}\,\msun$ black hole; and its soft X-ray flux has not changed over 19 years (2.7 years in the rest frame; Section~\ref{sec:chandra}). In both the covering-factor and super-Eddington scenarios, these conditions are expected to produce normal X-ray emission. Therefore, X-ray-normal accretion occurs at $z\approx6$, as in the luminous quasars \citep{Vito2019}, and the contrast with the JWST-detected AGN population points to a role for the accretion state or the nuclear gas rather than for cosmic epoch.

\subsection{The black hole and its host} \label{sec:bhhost}
The black hole is $\approx2.9\%$ (0.7--7\%) of the stellar mass, or $\approx2\%$ if $M_*$ is underestimated as discussed in Section~\ref{sec:pipes}, 0.5--1.5\,dex above the local relations for AGN hosts and bulges \citep{ReinesVolonteri2015,KormendyHo2013} and close to that inferred for JWST AGN at $z=4$--7 \citep{Pacucci2023}, whose selection favors over-massive black holes \citep{Li2025}. It is also $\approx1$\,dex above the average ratio, $\approx0.3\%$, of the X-ray-selected broad-line AGN of the Chandra COSMOS Legacy survey at $z<2.5$, which span similar black-hole masses ($10^{7-9.5}\,\msun$) and Eddington ratios (median $\approx0.1$) and show no significant evolution of $M_{\rm BH}/M_*$ with redshift \citep{Suh2020}. The photometric host mass and the local bulge relations had predicted $M_{\rm BH}\approx(1$--$2.5)\times10^8\,\msun$, 2--6 times below the virial mass.

\subsection{Comparison with dust-reddened quasars} \label{sec:redqso}
The reddening and spectral type of ADRIANO resemble those of the dust-reddened type~1 quasars found at lower redshift, such as the radio- and near-infrared-selected F2M quasars \citep{Glikman2012}, which have been interpreted as a short, merger-driven phase in which a newly fueled quasar clears its dust \citep{Hopkins2008,Glikman2015}. A connection is, however, uncertain: ADRIANO is at a much higher redshift, accretes at a lower Eddington ratio ($\lambda_{\rm Edd}\approx0.07$, against 0.3--2.3 for most F2M quasars observed in X-rays; \citealt{Glikman2024}), shows no merger features or companion, although $(1+z)^4$ dimming would hide faint tidal debris, and is not detected in the radio. ADRIANO could be a later, more quiescent stage of a similar dusty phase, but the present data cannot establish this.

\subsection{Growth history and seeding} \label{sec:seeds}
At its present Eddington ratio the black hole grows by $\approx0.9\,\msun$\,yr$^{-1}$ and $e$-folds in $\approx690$\,Myr for a radiative efficiency $\epsilon=0.1$ \citep{Salpeter1964}, comparable to the age of the Universe, so most of its mass was assembled earlier and faster. For Eddington-limited growth with $\epsilon=0.1$, a $100\,\msun$ Population~III remnant formed at $z=25$--30 requires a time-averaged $\langle\lambda\rangle=0.9$--1.0, i.e. almost uninterrupted Eddington-limited accretion for 800\,Myr, or super-Eddington episodes, whereas seeds of $10^4\,\msun$ ($z=20$), $10^5\,\msun$ ($z=15$--17) and $10^6\,\msun$ ($z=15$) require 0.7, 0.6 and 0.5. For $\epsilon=0.2$ these values double, excluding light seeds without super-Eddington growth.

The host adds a model-dependent constraint. About $10^{9}\,\msun$ of stars were in place 200\,Myr before observation (Section~\ref{sec:pipes}); had the black hole kept its present Eddington ratio, it would then have had $\sim5\times10^{8}\,\msun$, or $M_{\rm BH}/M_*\sim50\%$, the black-hole-first configuration expected when a heavy seed forms in a halo with little stellar mass \citep{Natarajan2017}, whereas near-Eddington growth during the burst allows $\sim10^{7}\,\msun$ ($\sim1\%$). The burst, with a black-hole accretion to star-formation ratio of $\approx0.005$ over 100\,Myr, has been lowering $M_{\rm BH}/M_*$; the present rates match the mass ratio for the high-metallicity solutions, while for the solar-capped one, with its lower SFR, the black hole is again outgrowing its host. The over-massive phase predicted for heavy seeds \citep{Natarajan2017,RicarteNatarajan2018,Trinca2022} would then predate the burst, and by $M_{\rm BH}\sim10^{9}\,\msun$ much of the seed's imprint on the mass ratio is erased: a heavy seed is consistent with this history, but the unknown past accretion rate and the uncertain stellar assembly history do not determine the seed mass.

\section{Summary and conclusions} \label{sec:summary}
Among the Chandra-detected sources in COSMOS, ADRIANO (\src, cid\_3440) is the only one with a JWST-based photometric redshift above six, a secure counterpart and a spectrum. At $z=\zspec$, it is the highest-redshift serendipitously X-ray-selected AGN with a spectroscopic redshift (Section~\ref{sec:xnormal}). We find:
\begin{enumerate}
\item NIRSpec places it at $z=\zspec$ and reveals broad \Ha\ (FWHM $\approx5700$\,km\,s$^{-1}$), weak broad \Hb\ and no broad \ion{Mg}{2}: a type 1.8--1.9 AGN behind $A_V\approx2.8$, with AGN-excited narrow lines.
\item Chandra detects it in the 0.5--2\,keV band (13 net counts, $L_{2-10}\approx1.6\times10^{44}$\,erg\,s$^{-1}$); the spectrum is consistent with $\Gamma\approx2$ and a Compton-thin column, and the X-ray-to-bolometric ratio is consistent with that of the overall AGN population.
\item The host is compact ($r_e\approx1$\,kpc), concentrated and round, with $M_*\approx10^{10.3-10.4}\,\msun$; the models place half of its stellar mass assembly within the last $\sim100$\,Myr.
\item The black hole has $\log(M_{\rm BH}/\msun)=8.8\pm0.2$ and $\lambda_{\rm Edd}=0.07\pm0.05$, and is $\approx3\%$ of the stellar mass.
\item The black hole requires $\langle\lambda\rangle\approx0.5$--0.7 from a $10^5$--$10^6\,\msun$ seed and near-continuous Eddington-limited growth from a stellar-mass seed; the recent assembly of the host allows a black-hole-first history, consistent with a heavy seed, but does not uniquely constrain the seed mass.
\end{enumerate}

A single object gives only a lower limit on how common X-ray-normal AGN are at $z\approx6$ (Section~\ref{sec:xnormal}); measuring their space density requires modeling the X-ray sensitivity, the completeness of the counterpart selection and the spectroscopic coverage. If the X-ray weakness of the JWST broad-line AGN depends on the accretion state or the nuclear gas, as the comparison with ADRIANO suggests, the fraction detected in X-rays should rise with black-hole mass and for Seyfert-like narrow-line ratios, and fall with Eddington ratio and broad-line equivalent width.

The present Chandra data cannot measure the column: at $z\approx6$, columns up to $\sim10^{23}$\,cm$^{-2}$ barely affect the observed band, and with $\sim13$ net counts slope and absorption are degenerate. Separating $10^{22}$ from $10^{23}$\,cm$^{-2}$ needs several hundred counts, or $\sim1$\,Ms with XMM-Newton. Higher-resolution NIRSpec spectroscopy would resolve broad \Hb\ and \nii\ and test for Balmer absorption, and MIRI imaging would detect the hot dust re-radiating the obscured nuclear emission.

\begin{acknowledgments}
ADRIANO is named after Adriano Cappelluti, the first author's son. This work is based on observations made with the NASA/ESA/CSA James Webb Space Telescope, obtained at the Space Telescope Science Institute, operated by AURA under NASA contract NAS 5-03127; these observations are associated with programs JWST GO~\#1727 (COSMOS-Web) and JWST GO~\#7417. Support for this work was provided by NASA through grant JWST-GO-07417 awarded by the Space Telescope Science Institute, which is operated by the Association of Universities for Research in Astronomy, Inc., under NASA contract NAS 5-26555. 
NC, JS and AJK acknowledge STScI Grant \# JWST-AR-03303.002-A.
The scientific results reported in this article are based on observations made by the Chandra X-ray Observatory \citep{Weisskopf2000}.
Generative AI (Claude, Anthropic) was used to write analysis and plotting code, and edit the manuscript text. The authors checked all results, figures, text and references and take full responsibility for the content of this article.
\end{acknowledgments}

\facilities{CXO (ACIS), JWST (NIRCam, NIRSpec), HST (ACS)}
\software{Astropy, NumPy, SciPy, Matplotlib, Bagpipes \citep{Carnall2018}, EAZY \citep{Brammer2008}, msaexp \citep{msaexp}}

\bibliography{references}{}
\bibliographystyle{aasjournalv7}

\end{document}